\documentclass[sigconf]{acmart}

\usepackage{multirow}
\usepackage{algorithm}
\usepackage{algorithmic}
\newtheorem{assumption}{Assumption}
\newtheorem{remark}{Remark}
\AtBeginDocument{%
  }

\setcopyright{cc}
\setcctype{by}
\copyrightyear{2026}
\acmYear{2026}
\acmDOI{10.1145/3770743.3804025}
\acmConference[DAC '26]{63rd ACM/IEEE Design Automation Conference}{July 26--29, 2026}{Long Beach, CA, USA}
\acmBooktitle{63rd ACM/IEEE Design Automation Conference (DAC '26), July 26--29, 2026, Long Beach, CA, USA}
\acmISBN{979-8-4007-2254-7/2026/07}

\begin{document}

\title{Provably Probabilistic Safe Controller Synthesis for Vision-Based Neural Network Control Systems}
\thanks{The authors acknowledge the support of the National Key R\&D Program of China (No. 2022YFA1005101) and the Natural Science Foundation of Hunan Province (No. 2026JJ70102).\hspace*{0.02cm} \textsuperscript{*}Both authors contributed equally to this research.\textsuperscript{\textdagger}Corresponding author: Hanrui Zhao; Liqian Chen. Email: \{hrzhao, lqchen\}@nudt.edu.cn.}

% \author{Qianlong Hu$^{1,*}$, Hanrui Zhao$^{1,*}$, Liqian Chen$^{1,\dagger}$, Zhengfeng Yang$^{2}$, Banghu Yin$^{1}$, Ji Wang$^{1}$}
% \affiliation{%
%  \institution{\textit{$^{1}$College of Computer Science and Technology, National University of Defense Technology, Changsha, China}\\
% \textit{$^{2}$Shanghai Key Lab of Trustworthy Computing, East China Normal University, Shanghai, China}
% }
% % \country{China}
% }
\author{Qianlong Hu\textsuperscript{1,*}, Hanrui Zhao\textsuperscript{1,\textdagger, *},
Liqian Chen\textsuperscript{1,\textdagger}, Zhengfeng Yang\textsuperscript{2},
Banghu Yin\textsuperscript{1}, Ji Wang\textsuperscript{1}}
\affiliation{%
 \institution{\textit{$^{1}$College of Computer Science and Technology, National University of Defense Technology, Changsha, China}\\
\textit{$^{2}$Shanghai Key Lab of Trustworthy Computing, East China Normal University, Shanghai, China}
}
\country{}
}
\renewcommand{\shortauthors}{Hu et al.}

\begin{abstract}
The prevalence of nonlinear systems in safety-critical domains
calls for controllers with safety guarantees, while vision-based control relies on high-dimensional images complicates both decision-making and formal safety analysis under uncertainty.
This paper proposes a provably safe controller synthesis method for vision-based neural network control systems. 
We first employ a conditional generative adversarial network (cGAN) to approximate the mapping from system states to visual observations and combine it with RL-based pretraining to build a verifiable closed-loop structure.
A data-driven model quantifies uncertainties from environmental perturbations, while martingale theory guides the learning of a stochastic barrier certificate (SBC) to provide rigorous probabilistic safety bounds. Furthermore, counterexamples from verification are used to alternately refine both the controller and certificate networks, ultimately yielding a controller with formally provable probabilistic safety guarantees. Experimental results on widely studied benchmarks demonstrate the efficiency and effectiveness of our approach.
\end{abstract}

%%%%%%%%%%%%%%%%%%%%5




\maketitle

\section{Introduction}\label{intro}

Neural network control systems (NNCSs)~\cite{sarangapani2018neural,hagan2002introduction} with strong nonlinear representation are widely used in safety-critical fields like autonomous driving, robotics, and UAVs~\cite{chen2015deepdriving,levine2018learning}. However, NNs are inherently vulnerable to perturbations~\cite{boloor2020attacking,cai2020detecting}, raising safety and reliability concerns. Vision-based NNCSs, which depend on high-dimensional images captured by sensors~\cite{kadron2021case,motta2001robot}, introduce significant
complexity, rendering the synthesis and formal verification of safe
controllers substantially more challenging.

% Deep reinforcement learning (DRL)~\cite{li2017deep} has emerged as a promising approach for learning control policies in complex, high-dimensional environments. By encoding desired behaviors through a reward function and continuously refining the control policy via interactions with the environment, DRL surpasses traditional supervised learning methods that rely on static, offline datasets. In vision-based control systems, DRL enables agents to learn control strategies directly from raw visual inputs, achieving impressive empirical performance~\cite{ebert2018visual,zhang2015towards}. However, despite these successes, DRL algorithms inherently rely on stochastic exploration and data-driven optimization, lacking formal reasoning about safety throughout the learning process. This gap underscores the necessity of integrating formal verification techniques with learning-based control, aiming to ensure that trained agents provide safety-assured state estimations and avoid catastrophic failures induced by unsafe decisions.

Despite significant advances in formal verification of NNCSs~\cite{lopez2023nnv,zhang2018efficient,chen2025verifying,wang2025verifying}, the verification of vision-based NNCSs remains at an early stage. The main challenge arises from the complexity of visual perception networks, which typically employ convolutional or transformer-based architectures, and the theoretical difficulty of reasoning about all possible high-dimensional visual inputs. A key solution is the approximation of the visual observation model, enabling vision-based controllers to map states to image observations and determine control actions from these observations. Existing approaches often utilize cGANs~\cite{mirza2014conditional} to approximate the perception system and integrate the cGAN with the controller into a unified network. This results in a manageable mapping from the explicitly defined low-dimensional state space and latent variables to control actions, facilitating the direct application of existing NN verification techniques to assess the safety of vision-based NNCSs.

% However, conventional NN verification techniques exhibit notable limitations when applied to vision-based NNCSs. For example, Xiang et al.~\cite{ma2025learning} propose a framework which integrates reachability analysis with cGANs observation model, introduces substantial over-approximation errors during abstraction. These errors lead to overly conservative verification results, high computational cost, and frequent false alarms in multi-step temporal reasoning. Moreover, such reachability-based approaches typically provide only qualitative safety assessments and fail to offer quantitative safety guarantees in the presence of environmental perturbations.
However, conventional NN verification methods exhibit notable limitations when applied to this field. For instance, reachability-based frameworks that combine cGANs with system analysis~\cite{ma2025learning} tend to produce large over-approximation errors, leading to overly conservative verification results, high computational costs, and frequent false alarms in multi-step temporal reasoning. Additionally, these approaches usually provide only qualitative safety assessments and fail to yield quantitative safety guarantees under environmental perturbations. 
% In contrast, deductive verification methods based on barrier certificates (BCs~\cite{prajna2004safety}) can provide safety guarantees over infinite time horizons. 
% Recent advances in neural BCs have improved computational efficiency and scalability for formal analysis of complex systems~\cite{zhao2023formal}, yet their applicability to vision-based verification remains largely unexplored.
% Although several studies have attempted to integrate safety synthesis for vision-based controllers with control barrier–function (CBF~\cite{ames2019control}) learning~\cite{emam2022safe}, where CBFs guide the training of safe policies, these approaches typically rely on online optimization during execution, incurring high computational cost and failing to provide formal global safety guarantees. In addition, their supervised learning paradigm often suffers from limited expressiveness and unstable loss convergence.
%%%%%%
In contrast, deductive verification methods based on barrier certificates (BCs~\cite{prajna2004safety}) can offer formal safety guarantees over infinite time horizons. Recent advances in neural BCs have significantly improved computational efficiency and scalability~\cite{zhao2023formal,edwards2024fossil}, yet their extension to vision-based verification remains largely unexplored. 
Although some attempts~\cite{emam2022safe,xiao2022differentiable} combine safety synthesis for vision-based controllers with control barrier function (CBF~\cite{ames2019control}), these methods rely on online optimization during execution, introducing substantial computational overhead and still lacking formal global safety guarantees. In addition, the supervised learning paradigm often suffers from limited expressiveness and unstable loss convergence.

To address these challenges, we propose a provably probabilistic safety controller synthesis framework for vision-based NNCSs and establishes a formally computable lower bound on safety probability. 
The framework uses a cGAN-based visual observation model to approximate system states from raw observations. These estimated states are then used to pre-train a high-performance controller with reinforcement learning. Subsequently, state disturbances caused by environmental perturbations are modeled from data, and their evolution is tracked throughout policy updates. This leads to a verifiable closed-loop system that supports formal safety analysis under uncertainty.
Building on this, we integrate martingale theory~\cite{hoeffding1963probability,chakarov2013probabilistic} with SBC~\cite{prajna2004stochastic} to verify the probabilistic safety of systems over infinite-horizon time and derive rigorous safety lower bounds. For computational efficiency, neural certificate networks are used to construct and train the SBC, while counterexamples generated during verification iteratively refine both the controller network and certificate candidates, ultimately producing a valid SBC and a controller provably safe with respect to it.

To the best of our knowledge, our method is the first to jointly leverage RL and SBC to synthesize high-performance vision-based controllers while providing formal safety guarantees of probabilistic safety bounds over unbounded steps.
The proposed approach achieves both strong control performance and high-probability safety, demonstrating its effectiveness and practicality for safe controller synthesis in vision-based NNCSs. The main contributions of this paper can be summarized as follows:
\begin{itemize}

    % \item We propose a provably probabilistic safe controller synthesis framework for vision-based neural network control systems, providing formal probabilistic safety guarantees under environmental disturbances.
    \item We propose a provably probabilistic safe controller synthesis framework for vision-based neural network control systems, providing formal probabilistic safety guarantees.

    \item We develop a learnable stochastic barrier certificate which leverages martingale theory and data-driven disturbance to enable probabilistic verification with formally certified lower bounds on safety.

    % \item We perform provably safe controller synthesis guided by stochastic barrier certificate to form a fully integrated closed-loop vision-based neural network control system with iterative policy refinement.
    % \item We synthesize provably safe controllers under the guidance of stochastic barrier certificates and iteratively refine both the certificate and the controller networks using counterexamples, improving efficiency and practicality.
    \item We synthesize provably safe controllers under the guidance of stochastic barrier certificates and iteratively refine both the certificate and controller networks using counterexamples, improving efficiency and practicality.
    
\end{itemize}
\section{Preliminaries}\label{pre}
We consider a discrete-time dynamical system:
\[
s_{t+1} = f(s_t, u_t), \quad 
o_t = g(s_t, z_t), \quad 
u_t = \pi(o_t)
\]
with initial state $s_{0}\in S_{0}$. Here \( f: S \times U \to S \) denotes the system dynamics, where \( S \subseteq \mathbb{R}^m \) represents the continuous state space and \( U \subseteq \mathbb{R}^n \) the control action space. The variables \( s_t \) and \( u_t \) denote the system state and control input at time step \( t \), respectively. The mapping \( g: S \times Z \to O \) characterizes the observation process, where \( z_t \in Z \) captures unobserved environmental perturbations, \( Z \subseteq \mathbb{R}^p \) denotes the perturbation space, \( o_t \in O \) denotes the corresponding visual observation, and \( O \subseteq \mathbb{R}^{H \times W} \) represents the observation space consisting of $H \times W$ grayscale images. The policy \( \pi: O \to U \) represents a vision-based control mechanism that maps observations \( o_t \) to the actions $u_t$. In this formulation, \( m, n, p \in \mathbb{N} \) denote the dimensions of the respective spaces, and $H, W \in \mathbb{N}$ denote the height and width of the image observations.

In this setting, dynamics \( f \) are assumed to be known, while both the observation function \( g \) and the control policy \( \pi \) are unknown. To obtain a tractable surrogate for the observation process, we approximate \( g \) using a cGAN that learns a mapping from pairs $(s,z)$ of system state \( s \) and latent variable \( z \) to visual observations \( o \)~\cite{katz2022verification}, where the generator is trained on datasets of images annotated with their associated system states within a conditional adversarial learning framework~\cite{mirza2014conditional,isola2017image}. The stochasticity of the system arises from the unobserved environmental variable \( z_t \), which affects the visual observation $o_t$, propagates through the policy $\pi(o_t)$, and ultimately affects the closed-loop state evolution. To facilitate uncertainty analysis, we introduce the following assumption.

\begin{assumption}
Let $z_0$ denote a reference environmental condition. There exists a mapping $F: S \times Z \to S$ determined by the system dynamics $f$, the observation function $g$, and the control policy $\pi$, such that for a given state $s \in S$ and environmental condition $z \in Z$, the next state is
$s^{\prime} = F(s, z)$.
Define the deviation in the system state due to environmental variations relative to the reference $z_0$ as
\[
\Delta s = F(s, z) - F(s, z_0) \in \Omega_\Delta, \quad \Omega_\Delta \subset \mathbb{R}^m.
\]
where $\Delta s$ is a random variable with Borel probability measure
$
\Delta s \sim \mu, \mu \in \mathcal{P}(\Omega_\Delta),
$
independent of the current state $s$. The closed-loop dynamics can then be written as
\[
s^{\prime} = \tilde{F}(s, z_0, \Delta s) = F(s, z_0) + \Delta s,
\]
where $\Delta s$ is sampled from the fixed distribution $\mu$.
\end{assumption}

Based on the above assumptions, we consider a stochastic discrete-time system
$
s_{t+1} = \tilde{F}(s_t, z_0, \Delta s)
$
with a Borel-measurable state space \(S \subseteq \mathbb{R}^m\), initial set \(S_0 \subseteq S\), and disturbance space \(\Omega_\Delta \subseteq \mathbb{R}^m\). We assume that \(S\) is compact and that \(\tilde{F}\) is Lipschitz continuous, which ensures that the system evolution is well-defined under stochastic disturbances \(\Delta s\). A system trajectory is defined as the sequence \((s_t, \Delta s)_{t \in \mathbb{N}_0}\), which induces a discrete-time Markov process~\cite{puterman2014markov} with probability measure \(\mathbb{P}_{s_0}\) and expectation operator \(\mathbb{E}_{s_0}\) for any initial state \(s_0 \in S_0\). Then, the probabilistic safety problem can be defined as follows:

\begin{definition}[Probabilistic Safety]
Let $X_u \subseteq S$ be a Borel measurable unsafe set in the state space $S \subseteq \mathbb{R}^m$. Let $p \in [0,1)$ denote a probability threshold. The goal is to learn a control policy $\pi$ such that, for any initial state $s_0 \in S_0$, the system avoids entering the unsafe set $X_u$ with probability at least $p$. Formally, we want to find a control policy $\pi$ satisfying $$
\mathbb{P}_{s_0} \big[ \text{Safe}(X_u) \big] \ge p,
$$
where $\text{Safe}(X_u) = \{ (s_t, \Delta s)_{t \in \mathbb{N}_0} \mid \forall t \in \mathbb{N}_0, s_t \notin X_u \}$
is the set of all trajectories that never enter the unsafe set $X_u$.
Here, $\mathbb{P}_{s_0}$ is the probability measure induced by the initial state $s_0$ and the stochastic disturbances $\Delta s$, ensuring that the system remains in the safe region $S \setminus X_u$ with at least probability $p$ over an infinite horizon.
\end{definition}

To formally characterize such safety guarantees, we introduce a stochastic barrier certificate (SBC~\cite{prajna2004stochastic}) that captures the relationship among system states, disturbances, and safety constraints. Serving as a Lyapunov-like certificate~\cite{she2015safety}, SBC ensures that the synthesized control policy satisfies the desired safety probability bound throughout the closed-loop evolution.

\begin{theorem}\label{sbc}
Let $S$ be the state space, $S_0 \subseteq S$ the initial set, and $X_u \subseteq S$ the unsafe set. Let $p \in [0,1)$ denote the probability threshold. A continuous function $B : S \rightarrow \mathbb{R}$ is said to satisfy the SBC with respect to $S_0$, $X_u$, and $p$ if it satisfies:
\begin{description}
\item[(i)] $B(s) \ge 0$ for each $s \in S$,
\item[(ii)] $B(s) \le 1$ for each $s \in S_0$,
\item[(iii)] $B(s) \ge \dfrac{1}{1-p}$ for each $s \in X_u$,
\item[(iv)] There exists $\epsilon > 0$ such that for each $s \in S \setminus X_u$ at which $B(s) \le \dfrac{1}{1-p}$, we have $
    B(s) \ge 
    \mathbb{E}_{\Delta s \sim \mu}
    \big[B(\tilde{F}(s, z_0, \Delta s))\big] + \epsilon$.
\end{description}
If an SBC is found, the probability of entering the unsafe region can be guaranteed to be less than 1-p, which means that the probability of system safety can be guaranteed to be at least $p$.
\end{theorem}
\begin{figure*}[htbp]
    \centering
    \includegraphics[width=7in]{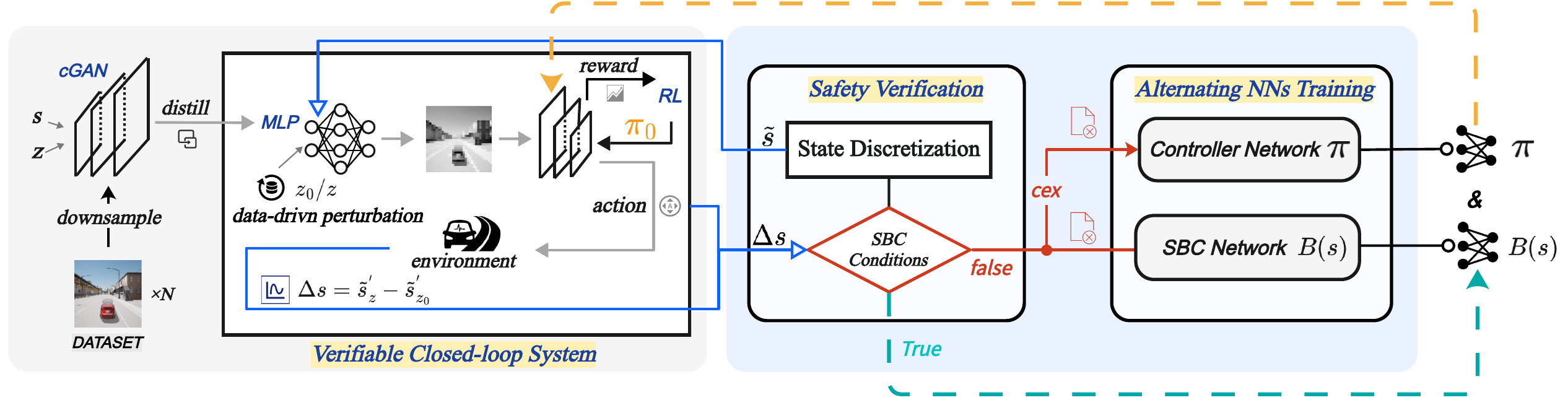}
    \caption{
    % The pipeline of {\it SafePVC}. The left block illustrates the observation {\it approximator}, which performs cGAN-based state--image mapping and RL-based pretraining of the initial controller $\pi_0$. After obtaining $\pi_0$, it is deployed in the NNCS under environmental perturbations to generate a data-driven state perturbation distribution. This distribution, together with the entire NNCS network, is provided to the \textit{verifier} in the right block. The pretrained controller is then evaluated by synthesizing an SBC that verifies probabilistic safety under perturbations $\Delta s$, yield from discretization states $\tilde{s}$. If the SBC's posterior feasibility conditions are violated, counterexamples (cex) are extracted to alternately refine both the controller and the SBC networks. The updated controller is fed back into the NNCS to update the state perturbation distribution, and this iterative process continues until a valid SBC and its provably probabilistic safe controller $\pi$ are obtained.
    The pipeline of {\it SafePVC}. The left block presents the observation \textit{approximator}, which uses a cGAN-based state–image mapping and RL-based pretraining to construct a verifiable closed-loop system (VCLS) with an initial controller $\pi_0$. After obtaining $\pi_0$, the VCLS executes under environmental perturbations to obtain a data-driven state disturbance distribution. This distribution, together with the full VCLS, is then passed to the controller \textit{generator} in the right block. The pretrained controller is evaluated by synthesizing an SBC that certifies probabilistic safety under disturbance $\Delta s$ derived from discretized states $\tilde{s}$. If the SBC violates posterior feasibility, counterexamples (cex) are extracted to alternately refine both the controller and SBC networks. The refined controller is reinserted into the VCLS to update the disturbance distribution, and this loop continues until both a valid SBC $B(s)$ and a controller $\pi$ with provable probabilistic safety are obtained.
    }
    \label{fig:architecture}
\end{figure*}

\section{The Framework of Provably Probabilistic Safe Controller Synthesis}\label{met}

In this section, we present a closed-loop framework named {\it SafePVC} for synthesizing provably probabilistic safe controllers for vision-based neural network control systems. As illustrated in Fig.~\ref{fig:architecture}, the framework consists of two core components: an observation {\it approximator} and a controller {\it generator}. The observation {\it approximator} provides an explicit, analytically tractable visual input model and pretrains well-performance controller policies using RL, while the controller {\it generator} employs neural SBCs to assess the probabilistic safety of these policies under environmental perceptions and uses counterexamples identified during verification to refine the controller network. This iterative process continues until yields a vision-based DNN controller equipped with a valid SBC providing formal provable probabilistic safety guarantees.

\subsection{Verifiable Closed-loop System Construction}\label{approx}
In this subsection, we construct an end-to-end verifiable closed-loop control system that transforms the otherwise intractable vision-based NNCS into a form amenable to formal analysis. The system maps the state $s$ and latent variable $z$ to a vision-based control policy together with a quantitative estimation of environmental perturbations. As illustrated in the left block of Fig.~\ref{fig:architecture}, the procedure consists of three tightly coupled steps: i) a conditional generative model for perception, ii) a distillation process that produces a verification-friendly MLP model, and iii) a reinforcement learning module for pre-training a robust control policy network.

{\bf {[cGAN-based Perception Model].}} We employ a cGAN where generator $\mathcal{G}(s,z)$ produces observations conditioned on state $s$ and environmental perturbation $z$, while discriminator $\mathcal{D}$ distinguishes real from generated observations. The model is pre-trained with orthogonal initialization using the objective:
\begin{equation*}
\min_{\mathcal{G}}\max_{\mathcal{D}} \;
\mathbb{E}_{(o,s) \sim p_{\text{data}}}[\log D(o, s)] + 
\mathbb{E}_{s \sim p_s, z \sim p_z}[\log(1 - D(\mathcal{G}(s, z), s))],
\end{equation*}
where $p_{\text{data}}$ is the joint distribution of real state-observation pairs, $p_s$ the state distribution, and $p_z$ the environmental perturbation distribution. The discriminator maximizes the objective by classifying real and generated samples correctly, while the generator minimizes it by fooling the discriminator.

{\bf {[MLP Distillation with Lipschitz Regularization].}} To improve verification efficiency, the trained cGAN generator is distilled into a compact MLP model $g(s,z)$. Given paired samples produced by the teacher model $\mathcal{G}$, the student MLP is optimized to minimize the following distillation loss:
% \begin{equation*}
% \mathcal{L}_{\text{distill}} = \mathcal{L}_{L2} + \lambda_{\text{lip}} \mathcal{L}_{\text{lip}},    
% \end{equation*}
% where 
% $
% \mathcal{L}_{L2} = \| G(s,z) - \mathcal{M}(s,z) \|_2^2
% $
\vspace{-5pt}
\begin{equation*}
\mathcal{L}_{\text{distill}} =\| \mathcal{G}(s,z) - g(s,z) \|_2^2 + \lambda_{\text{lip}} \mathcal{L}_{\text{lip}},   
\vspace{-5pt}
\end{equation*}where the squared $\ell_2$-norm term 
$\| \mathcal{G}(s,z) - g(s,z) \|_2^2$
enforces output consistency, and $\mathcal{L}_{\text{lip}}$ is the spectral Lipschitz loss controlling the global Lipschitz constant of $g$, which ensures the distilled perception model retains the expressiveness of the cGAN while offering verifiability through bounded Lipschitz continuity. 

In details, the loss $\mathcal{L}_{\text{lip}}$ is computed by estimating the spectral norm of each linear layer via power iteration and combining it with the Lipschitz factors of activation and BatchNorm layers, where the latter contribute through their scaling coefficients. This yields a principled approximation of the global Lipschitz constant of the neural network.

{\bf [Vision-Based Controller Training with PPO].} We train a vision-based controller $\pi_\theta(a|o)$ using proximal policy optimization (PPO)~\cite{schulman2017proximal}, where the policy makes decisions based on state estimates derived from perceptual observations $o = g(s,z)$. The PPO clipped surrogate objective is
\vspace{-5pt}
\[
L(\theta) = \hat{\mathbb{E}}_t \Big[ \min \Big( r_t(\theta) \hat{A}_t, \text{clip}\big(r_t(\theta), 1-\epsilon, 1+\epsilon\big) \hat{A}_t \Big) \Big],
\vspace{-5pt}
\]
where $\hat{\mathbb{E}}_t$ denotes the empirical expectation over timesteps, $r_t(\theta) = \frac{\pi_\theta(a_t \mid o_t)}{\pi_{\theta_{\text{old}}}(a_t \mid o_t)}$ is the probability ratio with $\theta_{\text{old}}$ denoting the policy parameters from the previous update, and $\hat{A}_t$ is the advantage estimator. We pretrained a controller $\pi_0$ using these state estimates via a third-party RL framework~\cite{raffin2021stable}.

\begin{remark}[Data-Driven Disturbance Estimation]
After constructing the closed-loop system, a data-driven approach is employed to quantitatively characterize the disturbance term $\Delta s$, capturing how environmental perturbations affect system dynamics.

For a given set of states $\mathcal{S} = \{s_1, \dots, s_{N_{\mathcal{S}}}\}$, we generate $N$ perturbation samples for each $s_i$, compute the next-step states $s^{\prime}_{i,z_0}$ under baseline control $z_0$ and $s^{\prime}_{i,z}$ under perturbed control $z$, and define the disturbance as $\Delta s_i = s^{\prime}_{i,z} - s^{\prime}_{i,z_0}$. By statistically analyzing the distribution of $\Delta s$ across all states and perturbation samples, we obtain the corresponding state disturbance distribution, which serves as the basis for subsequent system verification.
\end{remark}

\subsection{SBC-Guided Provably Probabilistic Safe Controller Synthesis}
\label{verification}

In this section, as shown in the right block of Fig.~\ref{fig:architecture},  we first employ the SBC conditions from Theorem~\ref{sbc} to rigorously verify the probabilistic safety of the visual-based control $\pi_0$ previously obtained through RL. And then, violations identified during verification trigger counterexample-guided refinement, iteratively improving the policy until SBC-guaranteed probabilistic safety is achieved. 

\subsubsection{Neural SBC Synthesis}
% \noindent\textbf{[Neural SBC Synthesis].}

We adopt a learning-and-verification paradigm to construct a neural SBC, building on prior evidence that neural certificate construction yields effective~\cite{zhao2023formal,edwards2024fossil}. A neural network $B(\mathbf{s})$ is used as a proxy to approximate a candidate stochastic barrier function by minimizing a composite loss function 
\vspace{-2pt}
$$
\mathcal{L}_{L} = \mathcal{L}_{\text{dec\_L}} + \lambda_R \mathcal{L}_{\text{region}} + \lambda_{L} \mathcal{L}_{\text{lip\_L}},
\vspace{-2pt}
$$ 
designed to penalize violations of the conditions in Theorem~\ref{sbc}.

\noindent\textbf{[Expected Decrease Condition ($\mathcal{L}_{\text{dec\_L}}$)].} 
The dominant term $\mathcal{L}_{\mathrm{dec\_L}}$ implements the martingale-based expected decrease condition~\cite{lechner2022stability}, which encourages the conditional expectation of the SBC value at the next state to lie strictly below a scaled current value:
\vspace{-2pt}
\[
\mathcal{L}_{\mathrm{dec\_L}} = \mathbb{E}_{s_t} \Big[ \max \big( 0, \mathbb{E} [ B(s_{t+1}) \mid s_t ] - \gamma B(s_t) + \epsilon \big) \Big],
\vspace{-2pt}
\]
where $\gamma\in(0,1]$ and $\epsilon>0$ impose a strict decrease margin. The inner expectation is typically estimated via Monte-Carlo sampling~\cite{shapiro2003monte} over next states $s_{t+1}$ drawn from the system dynamics conditioned on $s_t$.

\noindent\textbf{[Region Constraints ($\mathcal{L}_{\text{region}}$)].}
% b) \textit{Region Constraints ($\mathcal{L}_{\text{region}}$).}
To satisfy the initial‐state and safety requirements, $\mathcal{L}_{\text{region}}$ penalizes violations of the boundary conditions on samples from the initial set $S_0$ and unsafe set $S_u$. 

By the way, a regularization term $\mathcal{L}_{\text{lip\_L}}$ is incorporated into the loss function of $B(s)$ to constrain its Lipschitz $\ell_2$ constant, thereby facilitating the next verification process outlined in Theorem~\ref{ver_sbc}.

To formally check the validity of learned SBC candidates, each condition of the SBC in Theorem~\ref{sbc} must be rigorously verified. Condition (i) can be satisfied by appropriately designing the neural network architecture, while conditions (ii) and (iii) are verified via interval propagation techniques~\cite{xu2020automatic,gowal2018effectiveness}. Specifically, we leverage the state-of-the-art neural network verification tool $\alpha$-$\beta$-Crown~\cite{zhang2022general} and determine satisfaction based on the computed interval bounds. For condition (iv), we establish the following theorem:

\begin{theorem}\label{ver_sbc}
Let $\tilde{F}(s, z_0, \Delta s) = f(s, \pi(g(s, z_0))) + \Delta s$, and $B : S \to \mathbb{R}$ be a Lipschitz continuous function with constant $L_B$. Suppose $f$, $\pi$, and $g$ have Lipschitz constants $L_f$, $L_\pi$, and $L_g$, respectively, and let $\tau > 0$ bound $\|s - \tilde{s}\|_2 \le \tau$ for $s, \tilde{s} \in S$. Define
$
K = \tau \cdot L_B \cdot \big(1 + L_f \sqrt{1 + (L_\pi L_g)^2}\big),
$
 if there exists $\tilde{s} \in S$ such that
$
B(\tilde{s}) - \mathbb{E}_{\Delta s \sim \mu} \big[ B(\tilde{F}(\tilde{s}, z_0, \Delta s)) \big] - K \ge \epsilon,
$
then for any $s \in S$ with $\|s - \tilde{s}\|_2 \le \tau$, we have
$
B(s) - \mathbb{E}_{\Delta s \sim \mu} \big[ B(\tilde{F}(s, z_0, \Delta s)) \big] \ge \epsilon.
$
\end{theorem}

{\em Proof.}
Let $s \in S$ satisfy $\|s - \tilde{s}\|_2 \le \tau$. By the Lipschitz continuity of $B$ with constant $L_B$, we have
\begin{equation}
B(s) \ge B(\tilde{s}) - L_B \|s - \tilde{s}\|_2 \\
\ge B(\tilde{s}) - \tau L_B. \label{eq:B_lower}
\end{equation}

For the expectation term, using the Lipschitz properties of $B$, $f$, $\pi$, and $g$ with constants $L_B$, $L_f$, $L_\pi$, and $L_g$, respectively, we have
\begin{flalign}
&\mathbb{E}_{\Delta s \sim \mu} [B(\tilde{F}(s, z_0, \Delta s))] = \mathbb{E}_{\Delta s \sim \mu} [B(f(s, \pi(g(s, z_0))) + \Delta s)] \notag\\
&\le \mathbb{E}_{\Delta s \sim \mu} [B(f(\tilde{s}, \pi(g(\tilde{s}, z_0))) + \Delta s)] \notag\\
&\quad + L_B \, \| f(s, \pi(g(s, z_0))) - f(\tilde{s}, \pi(g(\tilde{s}, z_0))) \|_2 \notag\\
&\le \mathbb{E}_{\Delta s \sim \mu} [B(\tilde{F}(\tilde{s}, z_0, \Delta s))] \notag\\
&\quad + L_B L_f \sqrt{\|s - \tilde{s}\|_2^2 + \|\pi(g(s, z_0)) - \pi(g(\tilde{s}, z_0))\|_2^2} \notag\\
&\le \mathbb{E}_{\Delta s \sim \mu} [B(\tilde{F}(\tilde{s}, z_0, \Delta s))] + \tau L_B L_f \sqrt{1 + (L_\pi L_g)^2}. \label{eq:expect_upper}
\end{flalign}

Combining \eqref{eq:B_lower} and \eqref{eq:expect_upper}, we obtain
\begin{flalign}
& B(s) - \mathbb{E}_{\Delta s \sim \mu} [B(\tilde{F}(s, z_0, \Delta s))] \notag\\
&\ge B(\tilde{s}) - \mathbb{E}_{\Delta s \sim \mu} [B(\tilde{F}(\tilde{s}, z_0, \Delta s))] - \tau L_B \big(1 + L_f \sqrt{1 + (L_\pi L_g)^2}\big) \notag\\
&= B(\tilde{s}) - \mathbb{E}_{\Delta s \sim \mu} [B(\tilde{F}(\tilde{s}, z_0, \Delta s))] - K.
\end{flalign}

By assumption, $B(\tilde{s}) - \mathbb{E}_{\Delta s \sim \mu} [B(\tilde{F}(\tilde{s}, z_0, \Delta s))] - K \ge \epsilon$, hence
\[
B(s) - \mathbb{E}_{\Delta s \sim \mu} [B(\tilde{F}(s, z_0, \Delta s))] \ge \epsilon.
\]
\hfill $\square$
%%%%%%%%%%%%%%%%%%%%%%%%%%%%%%%%%%%%%%%%%%%%%%%%%5
% \noindent\textbf{[SBC-guided Controller Policy Synthesis].}
\subsubsection{SBC-guided Controller Policy Synthesis}
The policy $\pi$ is optimized to aggressively satisfy the expected decrease condition relative to the current candidate SBC $B(\mathbf{s})$, while adhering to robustness and behavioral constraints. The controller's loss function $\mathcal{L}_P$ is defined as:
\vspace{-3pt}
\[
\mathcal{L}_P = \mathcal{L}_{\text{dec\_P}} + \lambda_{P} \mathcal{L}_{\text{lip\_P}} + \lambda_M \mathcal{L}_{\text{mse}}.
\]

% a) \textit{Decrease Maximization ($\mathcal{L}_{\text{dec\_P}}$).}
\vspace{-3pt}
\noindent\textbf{[Decrease Maximization ($\mathcal{L}_{\text{dec\_P}}$)].}
The term $\mathcal{L}_{\text{dec\_P}}$ shares the same martingale loss structure as $\mathcal{L}_{\text{dec\_L}}$. When verification fails, the policy $\pi$ collects counterexamples generated during the verification process and computes this loss accordingly. The policy is then updated to minimize the loss, thereby encouraging the selection of actions that lead to a greater expected decrease in the SBC value.

\noindent\textbf{[Lipschitz Regularization ($\mathcal{L}_{\text{lip\_P}}$)].}
% b) \textit{Lipschitz Regularization ($\mathcal{L}_{\text{lip\_P}}$).}
The term $\mathcal{L}_{\text{lip\_P}}$ constrains the controller network’s local Lipschitz $\ell_2$ constant with respect to its inputs. This regularization enhances smoothness and improves the policy's robustness against input disturbances, in accordance with the requirements of Theorem~\ref{ver_sbc}.

To balance safety and performance, we introduce a behavioral similarity constraint $\mathcal{L}_{\text{mse}}$ that penalizes deviations from the pre-trained baseline $\pi_0$:
\vspace{-5pt}
\[
\mathcal{L}_{\text{mse}} = \mathbb{E}_{o} \left[ \left\| \pi(o) - \pi_{0}(o) \right\|_2^2 \right].
\]
% \noindent\textbf{[Alternating Optimization].}
% The synthesis process iterates between the two steps:
% \begin{itemize}
%     \item \textit{SBC Update (Fixed $\pi$):} The SBC parameters are optimized to minimize $\mathcal{L}_L$, establishing tighter probabilistic safety bounds for the current policy.
%     \item \textit{Policy Update (Fixed $B$):} The policy parameters are optimized to minimize $\mathcal{L}_P$, guiding the controller to generate safe actions that respect the established POF bounds.
% \end{itemize}

% This alternating procedure ensures a symbiotic optimization where $B$ certifies the safety of $\pi$, and $\pi$ is continuously refined to respect the increasingly stringent conditions imposed by $B$.

\vspace{-8pt}
\begin{remark}[Alternating Optimization]
To improve the training efficiency and convergence of both the controller network and the SBC network, the synthesis process adopts an alternating optimization scheme. Specifically, the procedure iterates between two steps:
\begin{itemize}
    \item \textit{SBC Update (fixed $\pi$):} The SBC parameters are optimized to minimize $\mathcal{L}_{L}$, yielding tighter probabilistic safety bounds for the current policy.
    \item \textit{Policy Update (fixed $B$):} The policy parameters are optimized to minimize $\mathcal{L}_P$, guiding the controller to produce actions that satisfy the probabilistic safety constraints established by the current SBC.
\end{itemize}

This alternating scheme establishes a symbiotic relationship: the SBC certifies the safety of the policy, while the policy is refined to satisfy increasingly stringent safety conditions. Compared with methods that jointly train controllers and barrier functions using supervised learning (e.g., CBF-based approaches~\cite{abdi2023safe,xiao2022differentiable}), our approach achieves improved training efficiency and faster convergence.
\end{remark}

\subsection{Overall Algorithm}\label{alg}
In this section, we present Algorithm~\ref{alg:SafePVC} to summarize the procedure called {\it SafePVC} of synthesizing a provably probabilistic safe controller for a vision-based neural network control system.
% The complete training framework is illustrated in Algorithm~\ref{alg:SafePVC}. 
%%%%%%%%%%%%%%%%%%%%%%%%%%%
% \begin{algorithm}[htbp]
% \caption{{\it SafePVC}: probabilistic safe vision-based  controller}
% \label{alg:SafePVC}
% \begin{algorithmic}[1]  % 
% \REQUIRE dataset $D = \{(s_i, o_i)\}$, system dynamics $f$, latent variable $z \sim U[-1,1]$, discrete system state space $S$

% \ENSURE stochastic barrier certificate SBC, controller network $\pi$

% \STATE $\mathcal{G}, \mathcal{D} \gets \text{cGAN}(D,z)$
% \STATE $g \gets \text{Distill}(\mathcal{G})$

% \STATE $\pi_0 \gets \text{InitController}()$
% \STATE $\pi_0 \gets \text{PPO}(\pi_0, f, S)$, $\pi \gets \pi_0$
% \STATE $\text{VCLS} \gets \text{Concat}(g, \pi_0)$

% \STATE $\text{SBC} \gets \text{InitSBC}()$
% \STATE $\Delta s \gets \text{Distribution\_Estimation}(\text{VCLS}, f, z_0, z, S)$
% \STATE $\text{iters} \gets 0$
% \WHILE{$(\text{SBC}, \text{VCLS}, z_0, \Delta s, S)$ not satisfied Theorem\ref{sbc}}
%     \STATE Collect ${Cexs}$ encountered during the verification process
%     \STATE $\text{SBC} \gets \text{Update}_{\text{SBC}}(\text{SBC}, \text{Loss}_{\text{SBC}}({Cexs}))$
%     \IF{iters $\bmod$ 10 == 0}
%         \STATE $\pi \gets \text{Update}_{\pi}(\pi, \text{Loss}_{\text{VCLS}}({Cexs}))$
%         \STATE $\Delta s \gets \text{Distribution\_Estimation}(\text{VCLS}, f, z_0, z, S)$
%     \ENDIF
%     \STATE $\text{iters} \gets \text{iters}+1$
% \ENDWHILE

% \RETURN SBC, $\pi$
% \end{algorithmic}
% \end{algorithm}
\vspace{-7pt}
\begin{algorithm}[htbp]
\caption{{\it SafePVC}: probabilistic safe vision-based  controller}
\label{alg:SafePVC}
\begin{algorithmic}[1]  % [1]表示每行显示行号
\REQUIRE dataset $D = \{(s_i, o_i)\}$, system dynamics $f$, latent variable $z \sim U[-1,1]$, discrete system state space $S$

\ENSURE stochastic barrier certificate $B(s)$, controller network $\pi$

\STATE $\mathcal{G} \gets \text{cGAN}(D,z)$
\STATE $g \gets \text{Distill}(\mathcal{G})$

\STATE $\pi_0 \gets \text{InitController}()$
\STATE $\pi_0 \gets \text{PPO}(\pi_0, f, S)$, $\pi \gets \pi_0$
\STATE $\text{VCLS} \gets \text{Concat}(g, \pi_0)$

\STATE $B(s) \gets \text{InitSBC}()$
\STATE $\Delta s \gets \text{Distribution\_Estimation}(\text{VCLS}, f, z_0, z, S)$
\STATE $\text{iters} \gets 0$
\WHILE{$(B(s), \text{VCLS}, z_0, \Delta s, S)$ not satisfied Theorem\ref{sbc}}
    \STATE Collect ${Cexs}$ encountered during the verification process
    \STATE $\text{SBC} \gets \text{Update}_{B(s)}(B(s), \text{Loss}_{B(s)}({Cexs}))$
    \IF{iters $\bmod$ m == 0}
        \STATE $\pi \gets \text{Update}_{\pi}(\pi, \text{Loss}_{\pi}({Cexs}))$
        \STATE $\Delta s \gets \text{Distribution\_Estimation}(\text{VCLS}, f, z_0, z, S)$
    \ENDIF
    \STATE $\text{iters} \gets \text{iters}+1$
\ENDWHILE

\RETURN $B(s)$, $\pi$
\end{algorithmic}
\end{algorithm}

% In Algorithm~\ref{alg:SafePVC}, Lines~1--2 correspond to the training and distillation of the observation model. 
% Lines~3--4 describe the pretraining of the controller using the reinforcement learning algorithm PPO. 
% Line~5 integrates the observation model and the controller network to construct the complete Verifiable Closed-loop System(VCLS). 
% Line~7 computes the state perturbation distribution under the current VCLS structure and environmental disturbances. 
% Line~9 determines whether the current VCLS and the SBC satisfy the predefined safety constraints. 
% Finally, Line 10--15 describe the counterexample-guided alternating training process between the SBC and the controller network, 
% which iteratively refines both safety verification and control performance.
\vspace{-7pt}
In Algorithm~\ref{alg:SafePVC}, Lines~1--2 correspond to the training and distillation of the observation model. 
Lines~3--4 describe the pretraining of the controller using the PPO algorithm. 
Line~5 integrates the observation model and the controller network to construct the complete verifiable closed-loop system (VCLS). 
Line~7 computes the state disturbance distribution under the current VCLS structure and environmental perturbations. 
Line~9 determines whether the current VCLS and the SBC satisfy the predefined safety constraints. 
Finally, lines 10--15 describe the counterexample-guided alternating training process between the SBC and the controller network, 
which iteratively refines both safety verification and control performance.

\section{Experiments}\label{exp}

In this section, we evaluate the proposed tool {\it SafePVC} in two simulated environments: the X-Plane 11 \cite{XPlane} flight simulator and the CARLA \cite{dosovitskiy2017carla} driving simulator. For both benchmarks, verifiable closed-loop systems are first constructed via the proposed MLP distillation with Lipschitz regularization technique based on cGAN. Subsequently, two ablation studies are conducted to assess the effectiveness of SBC-based verification-guided controller training, as well as the algorithm robustness of the certified probabilistic safety lower bounds of the controllers under varying disturbance intensities. All experiments were conducted on a Windows 11 machine equipped with 32-GB RAM and an AMD Ryzen 7 5800H CPU running at 3.2 GHz. The source code and more experimental details are available at ~\href{https://github.com/QLong01/artical}{https://github.com/QLong01/artical}.

\subsection{Experiment Setup} \label{subsec:exp_setup}
% We evaluate the proposed method in two simulation environments: 1) the X-Plane11\cite{XPlane} flight simulator and 2) the CARLA\cite{dosovitskiy2017carla} simulator. Existing baseline methods typically measure controller safety over a limited time horizon, and are unable to ensure reliable safety for stochastic systems over infinite or long-term horizons. This experiment assesses the practical effectiveness of our approach in such extended scenarios. Specifically, we conducted two sets of ablation studies to evaluate the impact of verification-guided training and state perturbations on the certified lower bound of the controller’s safety probability.

% \noindent\textbf{X-Plane11 Trajectory Tracking} We first implemented our approach on a trajectory tracking task within the X-Plane11 simulator. This task requires the aircraft to taxi along a predefined path. The system dynamics are governed by the following discrete-time equations:
\noindent\textbf{[X-Plane11 Trajectory Tracking].} It evaluates aircraft taxiing along a predefined path, requiring the controller to maintain stability and accurately follow trajectory constraints. The system dynamics are governed by the following discrete-time equations:
% \begin{equation*}
%     p_{k+1} = p_k + v \Delta t \sin \theta_k
% \end{equation*}
% \begin{equation*}
%     \theta_{k+1} = \theta_k + \frac{v}{L}\Delta t \tan \phi_k
% \end{equation*}
\vspace{-4pt}
$$
p_{k+1} = p_k + v \Delta t \sin \theta_k, \quad 
\theta_{k+1} = \theta_k + \frac{v}{L} \Delta t \tan \phi_k
\vspace{-4pt}
$$ 
where the aircraft state is defined by its lateral deviation \( p \in [-11, 11] \, \text{m} \) and heading angle deviation \( \theta \in [-30, 30]^\circ \). The parameters \( v = 5 \, \text{m/s} \), \( \Delta t = 0.05 \, \text{s} \), and \( L = 5 \, \text{m} \) represent the taxiing speed, controller update frequency, and wheelbase, respectively.

% \noindent\textbf{[CARLA Emergency Braking].} Subsequently, our method was also implemented in an emergency braking task within the CARLA simulator. This task requires the vehicle to approach a target point as rapidly as possible while guaranteeing that its speed is reduced below a safe threshold before reaching a specified distance. The system dynamics are governed by the following discrete-time equations:
\noindent\textbf{[CARLA Emergency Braking].} It requires the vehicle to approach a target point as rapidly as possible while guaranteeing that its speed is reduced below a safe threshold before reaching a specified distance. The system dynamics are governed by the following discrete-time equations:
% \begin{equation}
%     d_{k+1} = d_k - v_k \Delta t
% \end{equation}
% \begin{equation}
%     v_{k+1} = v_k - a_k \Delta t
% \end{equation}
\vspace{-4pt}
$$
d_{k+1} = d_k - v_k \Delta t, \quad v_{k+1} = v_k - a_k \Delta t
\vspace{-4pt}
$$
where the vehicle's state is defined by its distance to the destination \( d \in [5, 16] \, \text{m} \) and its current velocity \( v \in [0, 3] \, \text{m/s} \). The parameter \( \Delta t = 0.05 \, \text{s} \) denotes the controller's update frequency.

Furthermore, the control signals \( \phi_k \) (for the aircraft) and \( a_k \) (for the vehicle) are generated by an image-based controller. This controller first estimates the system state from images provided by a perception module, which approximates the actual system, and then computes the corresponding control actions via a DNN. During the pre-training phase of our experiment, the DNN controller was trained using the PPO reinforcement learning algorithm. The hyperparameters were set as: learning rate = \( 3\times10^{-4} \), batch size = 64, and training steps = 200k.
% Additionally, the control signals $\phi_k$ for the aircraft and $a_k$ for the vehicle are generated by the vision-based controller, which is trained as described in Section~\ref{pretraining}. 

% \subsection{Training and Evaluation of the Perception Model}
\subsection{Training of the Perception Model}
\label{subsec:per_sys}
% This system employs a conditional generative adversarial network (cGAN) to build the perception model. The model takes the system state $s$ and a latent variable $z$ as input, where $z \sim U(-1, 1)$ is used to represent environmental factors beyond the system state (e.g., weather, road conditions). In the X-Plane11 and CARLA simulation environments, the dimension of $z$ is set to 2 and 4, respectively, and the model correspondingly outputs grayscale images with resolutions of $8 \times 16$ and $32 \times 32$.
We adopt the method introduced in Section~\ref{approx}. In the X-Plane11 and CARLA simulation environments, the latent variable $z \sim U[-1, 1]$ is set to have dimensions of 2 and 4, respectively. Accordingly, the model generates grayscale images with resolutions of $8 \times 16$ and $32 \times 32$.

\begin{figure}[htbp]
    \centering
    \includegraphics[width=\columnwidth]{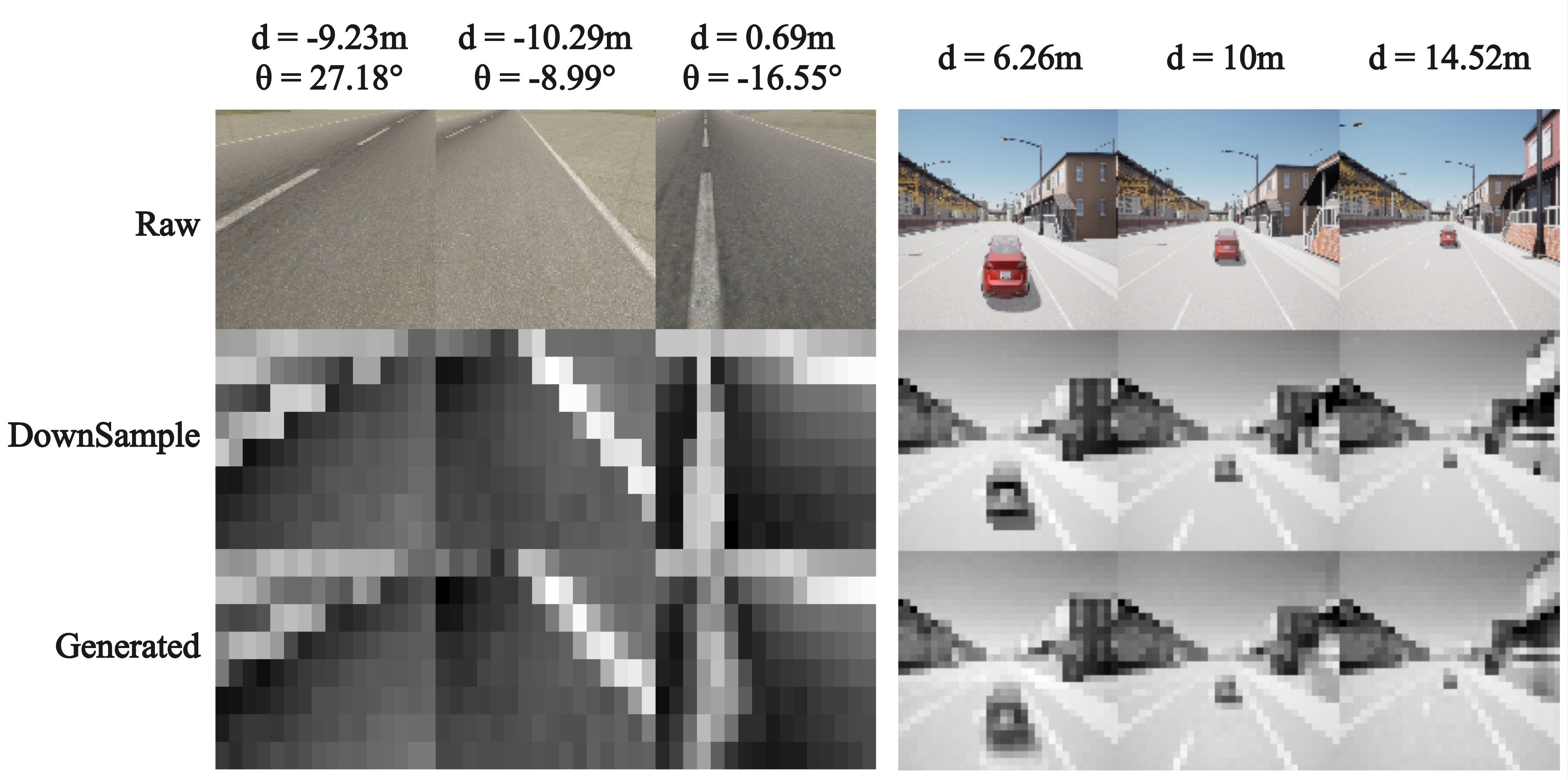}
    \caption{Comparison of perception model approximations in the X-Plane11 (left) and CARLA (right) simulation environments. Each group displays the raw input, downsampled image, and generated grayscale image. The corresponding state parameters, distance $d$ (m) and heading angle $\theta$ ($^\circ$), are shown above.}
    \label{fig:view}
\end{figure}

% To enable the cGAN to learn environmental perception, we collected 10,000 and 400 state-image data pairs from the X-Plane11 and Carla environments, respectively, during specified time intervals, followed by down-sampling. The training process consisted of two distinct phases. In the initial phase, we pre-trained the deconvolutional generator and discriminator. The network parameters were initialized orthogonally, and the training was guided by the binary cross-entropy loss function for gradient descent. The training parameters were set with a batch size of 128, a learning rate of $7 \times 10^{-4}$, and the process was run for 750 epochs. Subsequently, to enhance verification efficiency, the cGAN was distilled into a compact MLP model. A Lipschitz $L_2$ constraint was applied to ensure that the final model maintained strong mapping capabilities and high verification accuracy while being computationally efficient. During our experiments, We observed that training a cGAN with a small-scale dataset led to mode collapse. Under such conditions, supervised fine-tuning of an MLP yielded superior results. As illustrated in Figure \ref{fig:view}, the proposed observation model effectively learns the mapping from system states to environmental perception.
To enable the cGAN to learn environmental perception, we collected 10000 and 400 state-image data pairs from the X-Plane11 and Carla environments, respectively, during specified time intervals, followed by down-sampling. During our experiments, we observed that training a cGAN with a small-scale dataset led to mode collapse. Under such conditions, supervised fine-tuning of an MLP yielded superior results. As illustrated in Fig.~\ref{fig:view}, the proposed observation model effectively learns the mapping from system states to environmental perception.
\vspace{-8pt}
\subsection{Performance Evaluation of \textit{SafePVC}}\label{subsec:res}

The existing baseline methods typically measure controller safety over a limited time horizon, and are unable to ensure reliable safety for stochastic systems over infinite or long-term horizons. This part assesses the practical effectiveness of our approach in such extended scenarios. 
\begin{table}[htbp]
    \centering
    \caption{Verifiable Probabilistic Safety Lower Bounds}
    \label{tab:probabilistic_safety}
    \scalebox{0.85}{
    \begin{tabular}{c c c c}
        \toprule
        % Use \multirow with the 'b' (bottom) alignment option
        \multirow{2}{*}[-0.5ex]{\textbf{Benchmark}} & \multirow{2}{*}[-0.5ex]{\textbf{Fixed}} & \multicolumn{2}{c}{\textbf{Verification-Guided}} \\
        \cmidrule(lr){3-4} % Horizontal line spanning the sub-columns
        & & \textbf{Joint} & \textbf{Alternating} \\
        \midrule
        X-Plane11 Trajectory Tracking & 84.9\%(40 iters.) & OT & 92.1\%(35 iters.) \\
        CARLA Emergency Braking & 72.6\%(100 iters.) & OT & 94.2\%(100 iters.) \\
        \bottomrule
    \end{tabular}}
\end{table}

\begin{figure}[htbp]
    \centering
    \includegraphics[width=\columnwidth]{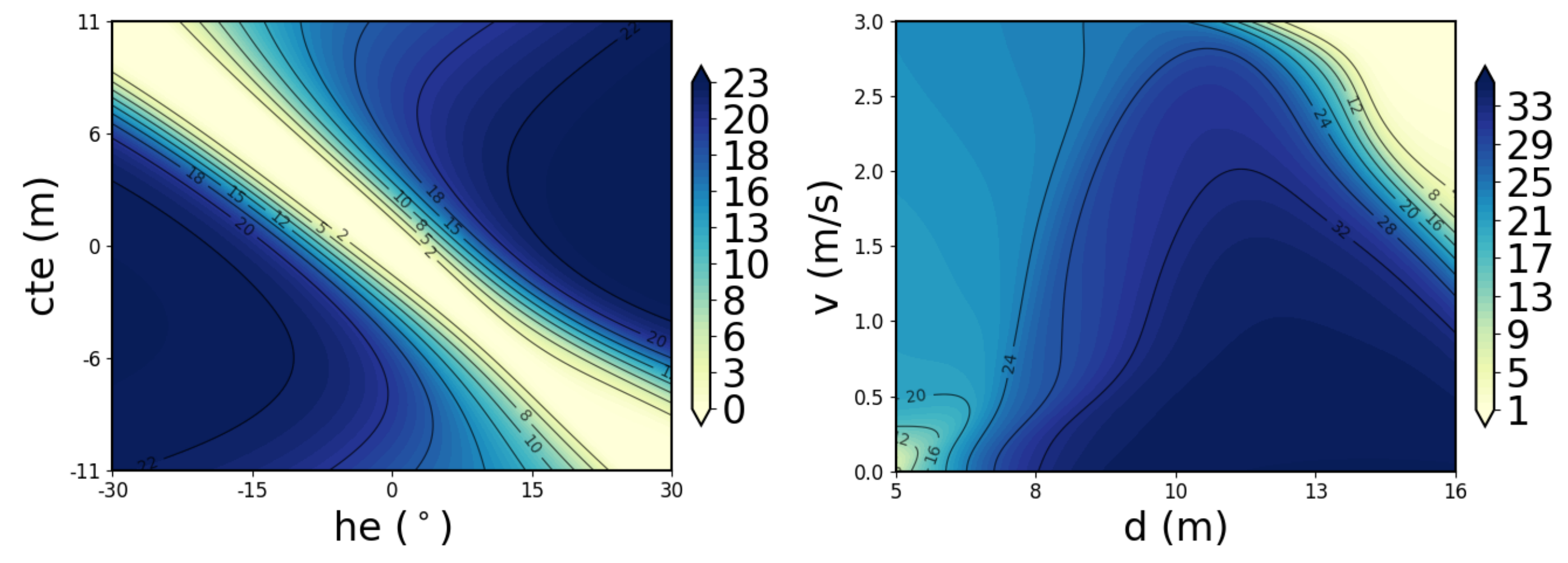}
    \caption{Visualization of the synthesized SBCs in verification-Guided training for X-Plane11 Trajectory Tracking (left) and CARLA Emergency Braking (right).}
    \label{fig:l_model}
\end{figure}

Specifically, we first evaluate the safety assurance efficacy of the verification-guided training methodology through an ablation study. Within a framework where the perception model parameters are frozen and the DNN policy network is pre-trained, we compare the effect of SBC synthesis under two conditions: i) using verification counter-examples during post-training, and ii) fixing the policy network parameters. For condition $\text{i}$), we benchmark our approach against the method proposed in previous work ~\cite{vzikelic2023learning}. The method in ~\cite{vzikelic2023learning} employs a joint loss function to achieve the synchronous update of both the barrier function and the learning network. In contrast, our verification-guided training employs an alternating optimization strategy: specifically, we perform $1$ round of policy network parameter updates after every $10$ rounds of barrier function training. The learning rates for the barrier function and the policy network are set to $1 \times 10^{-3}$ and $5 \times 10^{-3}$, respectively. The results are recorded in Table~\ref{tab:probabilistic_safety}, and the visualization of the synthesized SBC is illustrated in Fig.~\ref{fig:l_model}.

Table~\ref{tab:probabilistic_safety} shows that the fixed controller provides moderate safety guarantees, while the joint update scheme failed to converge within $100$ iterations (denoted as ``OT"), indicating potential instability when updating both networks simultaneously. In contrast, our verification-guided alternating optimization consistently achieves higher verifiable safety bounds with fewer iterations. These results demonstrate that alternating updates effectively leverage counterexamples to improve the learned SBC, yielding more reliable safety guarantees than both fixed and joint-update strategies.

\vspace{-8pt}

\vspace{-8pt}
\begin{figure}[htbp]
    \centering
    \includegraphics[width=\columnwidth]{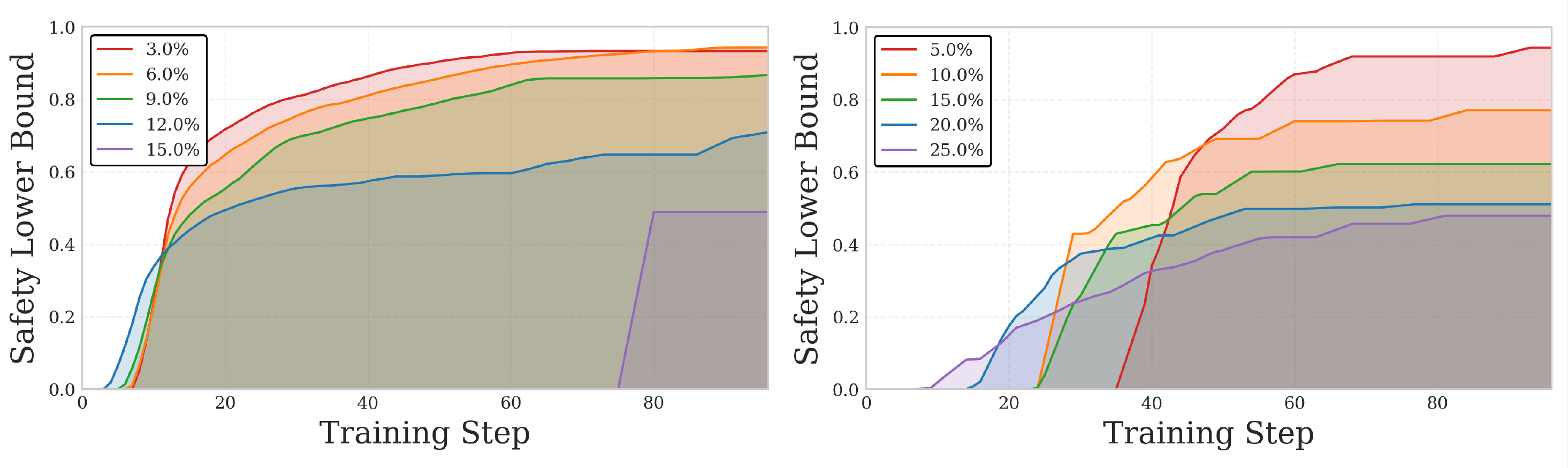}
    \caption{Maximum verifiable safety probability vs. training steps under different disturbances for X-Plane11 Trajectory Tracking (left) and CARLA Emergency Braking (right).}
    \label{fig:m_v}
\end{figure}

\vspace{-8pt}
Subsequently, we conducted a detailed analysis of the controller's safety guarantees under varying state disturbances as shown in Fig.~\ref{fig:m_v}. It is important to note that these state disturbances are not derived from real-world environmental perturbations via system-level network analysis. Instead, they are directly modeled as uniformly distributed within manually specified bounds to approximate potential extreme and adverse conditions. We compute the controller's safety probability under multiple disturbance magnitudes—corresponding to percentages of the span in each dimension of the state space—to approximately evaluate the algorithm's robustness across different disturbance strengths.

% As shown in the Fig.~\ref{fig:m_v}, the verifiable safety probability decreases noticeably as the perturbation magnitude increases in both benchmarks. However, under small perturbations, the algorithm can still maintain a relatively high safety probability.
\section{Conclusion}\label{c_l}
This paper presented a framework for synthesizing provably probabilistic safe controllers for vision-based neural network control systems. It employed a cGAN-based visual observation model and reinforcement learning to pretrain high-performance policies while capturing state disturbances induced by environmental perturbations. Stochastic barrier certificates guided by martingale theory provided formal probabilistic safety guarantees over unbounded time horizons, and counterexample-guided refinement improved both the controller and certificate networks. Experiments on benchmark tasks demonstrated the effectiveness, scalability, and robustness of the proposed approach.

In future work, we plan to explore higher-resolution image generation techniques to capture more complex environmental latent variables, enabling the verification of more diverse vision-based NNCS properties and the synthesis of controllers.
% \newpage
\bibliographystyle{ACM-Reference-Format}
\bibliography{main}

@book{sarangapani2018neural,
  title={Neural network control of nonlinear discrete-time systems},
  author={Sarangapani, Jagannathan},
  year={2018},
  publisher={CRC press}
}

@inproceedings{chen2015deepdriving,
  title={Deepdriving: Learning affordance for direct perception in autonomous driving},
  author={Chen, Chenyi and Seff, Ari and Kornhauser, Alain and Xiao, Jianxiong},
  booktitle={Proceedings of the IEEE international conference on computer vision},
  pages={2722--2730},
  year={2015}
}

@article{levine2018learning,
  title={Learning hand-eye coordination for robotic grasping with deep learning and large-scale data collection},
  author={Levine, Sergey and Pastor, Peter and Krizhevsky, Alex and Ibarz, Julian and Quillen, Deirdre},
  journal={The International journal of robotics research},
  volume={37},
  number={4-5},
  pages={421--436},
  year={2018},
  publisher={SAGE Publications Sage UK: London, England}
}

@article{boloor2020attacking,
  title={Attacking vision-based perception in end-to-end autonomous driving models},
  author={Boloor, Adith and Garimella, Karthik and He, Xin and Gill, Christopher and Vorobeychik, Yevgeniy and Zhang, Xuan},
  journal={Journal of Systems Architecture},
  volume={110},
  pages={101766},
  year={2020},
  publisher={Elsevier}
}

@inproceedings{cai2020detecting,
  title={Detecting adversarial examples in learning-enabled cyber-physical systems using variational autoencoder for regression},
  author={Cai, Feiyang and Li, Jiani and Koutsoukos, Xenofon},
  booktitle={2020 IEEE Security and Privacy Workshops (SPW)},
  pages={208--214},
  year={2020},
  organization={IEEE}
}

@inproceedings{kadron2021case,
  title={Case study: Analysis of autonomous center line tracking neural networks},
  author={Kadron, Ismet Burak and Gopinath, Divya and P{\u{a}}s{\u{a}}reanu, Corina S and Yu, Huafeng},
  booktitle={International Workshop on Numerical Software Verification},
  pages={104--121},
  year={2021},
  organization={Springer}
}

@article{katz2022verification,
  title={Verification of image-based neural network controllers using generative models},
  author={Katz, Sydney M and Corso, Anthony L and Strong, Christopher A and Kochenderfer, Mykel J},
  journal={Journal of Aerospace Information Systems},
  volume={19},
  number={9},
  pages={574--584},
  year={2022},
  publisher={American Institute of Aeronautics and Astronautics}
}

@article{zhao2023formal,
  title={Formal synthesis of neural barrier certificates for continuous systems via counterexample guided learning},
  author={Zhao, Hanrui and Qi, Niuniu and Dehbi, Lydia and Zeng, Xia and Yang, Zhengfeng},
  journal={ACM Transactions on Embedded Computing Systems},
  volume={22},
  number={5s},
  pages={1--21},
  year={2023},
  publisher={ACM New York, NY}
}

@article{emam2022safe,
  title={Safe reinforcement learning using robust control barrier functions},
  author={Emam, Yousef and Notomista, Gennaro and Glotfelter, Paul and Kira, Zsolt and Egerstedt, Magnus},
  journal={IEEE Robotics and Automation Letters},
  volume={10},
  number={3},
  pages={2886--2893},
  year={2022},
  publisher={IEEE}
}

@article{hoeffding1963probability,
  title={Probability inequalities for sums of bounded random variables},
  author={Hoeffding, Wassily},
  journal={Journal of the American statistical association},
  volume={58},
  number={301},
  pages={13--30},
  year={1963},
  publisher={Taylor \& Francis}
}

@article{mirza2014conditional,
  title={Conditional generative adversarial nets},
  author={Mirza, Mehdi and Osindero, Simon},
  journal={arXiv preprint arXiv:1411.1784},
  year={2014}
}

@inproceedings{isola2017image,
  title={Image-to-image translation with conditional adversarial networks},
  author={Isola, Phillip and Zhu, Jun-Yan and Zhou, Tinghui and Efros, Alexei A},
  booktitle={Proceedings of the IEEE conference on computer vision and pattern recognition},
  pages={1125--1134},
  year={2017}
}

@book{puterman2014markov,
  title={Markov decision processes: discrete stochastic dynamic programming},
  author={Puterman, Martin L},
  year={2014},
  publisher={John Wiley \& Sons}
}

@inproceedings{prajna2004safety,
  title={Safety verification of hybrid systems using barrier certificates},
  author={Prajna, Stephen and Jadbabaie, Ali},
  booktitle={International Workshop on Hybrid Systems: Computation and Control},
  pages={477--492},
  year={2004},
  organization={Springer}
}

@inproceedings{prajna2004stochastic,
  title={Stochastic safety verification using barrier certificates},
  author={Prajna, Stephen and Jadbabaie, Ali and Pappas, George J},
  booktitle={2004 43rd IEEE conference on decision and control (CDC)(IEEE Cat. No. 04CH37601)},
  volume={1},
  pages={929--934},
  year={2004},
  organization={IEEE}
}

@article{xu2020automatic,
  title={Automatic perturbation analysis for scalable certified robustness and beyond},
  author={Xu, Kaidi and Shi, Zhouxing and Zhang, Huan and Wang, Yihan and Chang, Kai-Wei and Huang, Minlie and Kailkhura, Bhavya and Lin, Xue and Hsieh, Cho-Jui},
  journal={Advances in Neural Information Processing Systems},
  volume={33},
  pages={1129--1141},
  year={2020}
}

@article{gowal2018effectiveness,
  title={On the effectiveness of interval bound propagation for training verifiably robust models},
  author={Gowal, Sven and Dvijotham, Krishnamurthy and Stanforth, Robert and Bunel, Rudy and Qin, Chongli and Uesato, Jonathan and Arandjelovic, Relja and Mann, Timothy and Kohli, Pushmeet},
  journal={arXiv preprint arXiv:1810.12715},
  year={2018}
}

@article{zhang2022general,
  title={General cutting planes for bound-propagation-based neural network verification},
  author={Zhang, Huan and Wang, Shiqi and Xu, Kaidi and Li, Linyi and Li, Bo and Jana, Suman and Hsieh, Cho-Jui and Kolter, J Zico},
  journal={Advances in neural information processing systems},
  volume={35},
  pages={1656--1670},
  year={2022}
}

@inproceedings{edwards2024fossil,
  title={Fossil 2.0: Formal certificate synthesis for the verification and control of dynamical models},
  author={Edwards, Alec and Peruffo, Andrea and Abate, Alessandro},
  booktitle={Proceedings of the 27th ACM International Conference on Hybrid Systems: Computation and Control},
  pages={1--10},
  year={2024}
}

@inproceedings{chakarov2013probabilistic,
  title={Probabilistic program analysis with martingales},
  author={Chakarov, Aleksandar and Sankaranarayanan, Sriram},
  booktitle={International Conference on Computer Aided Verification},
  pages={511--526},
  year={2013},
  organization={Springer}
}

@inproceedings{lechner2022stability,
  title={Stability verification in stochastic control systems via neural network supermartingales},
  author={Lechner, Mathias and Chatterjee, Krishnendu and Henzinger, Thomas A},
  booktitle={Proceedings of the aaai conference on artificial intelligence},
  volume={36},
  number={7},
  pages={7326--7336},
  year={2022}
}

@inproceedings{vzikelic2023learning,
  title={Learning control policies for stochastic systems with reach-avoid guarantees},
  author={{\v{Z}}ikeli{\'c}, {\DJ}or{\dj}e and Lechner, Mathias and Henzinger, Thomas A and Chatterjee, Krishnendu},
  booktitle={Proceedings of the AAAI Conference on Artificial Intelligence},
  volume={37},
  number={10},
  pages={11926--11935},
  year={2023}
}

@article{shapiro2003monte,
  title={Monte Carlo sampling methods},
  author={Shapiro, Alexander},
  journal={Handbooks in operations research and management science},
  volume={10},
  pages={353--425},
  year={2003},
  publisher={Elsevier}
}

@misc{schulman2017proximal,
      title={Proximal Policy Optimization Algorithms}, 
      author={John Schulman and Filip Wolski and Prafulla Dhariwal and Alec Radford and Oleg Klimov},
      year={2017},
      eprint={1707.06347},
      archivePrefix={arXiv},
      primaryClass={cs.LG},
      url={https://arxiv.org/abs/1707.06347}, 
}

@inproceedings{lopez2023nnv,
  title={NNV 2.0: The neural network verification tool},
  author={Lopez, Diego Manzanas and Choi, Sung Woo and Tran, Hoang-Dung and Johnson, Taylor T},
  booktitle={International Conference on Computer Aided Verification},
  pages={397--412},
  year={2023},
  organization={Springer}
}

@article{zhang2018efficient,
  title={Efficient neural network robustness certification with general activation functions},
  author={Zhang, Huan and Weng, Tsui-Wei and Chen, Pin-Yu and Hsieh, Cho-Jui and Daniel, Luca},
  journal={Advances in neural information processing systems},
  volume={31},
  year={2018}
}

@article{ma2025learning,
  title={Learning Vision-Based Neural Network Controllers with Semi-Probabilistic Safety Guarantees},
  author={Ma, Xinhang and Wu, Junlin and Sibai, Hussein and Kantaros, Yiannis and Vorobeychik, Yevgeniy},
  journal={arXiv preprint arXiv:2503.00191},
  year={2025}
}

@inproceedings{ames2019control,
  title={Control barrier functions: Theory and applications},
  author={Ames, Aaron D and Coogan, Samuel and Egerstedt, Magnus and Notomista, Gennaro and Sreenath, Koushil and Tabuada, Paulo},
  booktitle={2019 18th European control conference (ECC)},
  pages={3420--3431},
  year={2019},
  organization={Ieee}
}

@online{XPlane,
  author = {Laminar Research},
  title  = {X-Plane Flight Simulator},
  url    = {https://www.x-plane.com},
  year = {2017}
}

@inproceedings{dosovitskiy2017carla,
  title={CARLA: An open urban driving simulator},
  author={Dosovitskiy, Alexey and Ros, German and Codevilla, Felipe and Lopez, Antonio and Koltun, Vladlen},
  booktitle={Conference on robot learning},
  pages={1--16},
  year={2017},
  organization={PMLR}
}

@article{raffin2021stable,
  title={Stable-baselines3: Reliable reinforcement learning implementations},
  author={Raffin, Antonin and Hill, Ashley and Gleave, Adam and Kanervisto, Anssi and Ernestus, Maximilian and Dormann, Noah},
  journal={Journal of machine learning research},
  volume={22},
  number={268},
  pages={1--8},
  year={2021}
}

@article{xiao2022differentiable,
  title={Differentiable control barrier functions for vision-based end-to-end autonomous driving},
  author={Xiao, Wei and Wang, Tsun-Hsuan and Chahine, Makram and Amini, Alexander and Hasani, Ramin and Rus, Daniela},
  journal={arXiv preprint arXiv:2203.02401},
  year={2022}
}

@inproceedings{abdi2023safe,
  title={Safe control using vision-based control barrier function (V-CBF)},
  author={Abdi, Hossein and Raja, Golnaz and Ghabcheloo, Reza},
  booktitle={IEEE International Conference on Robotics and Automation},
  pages={782--788},
  year={2023},
  organization={IEEE}
}

@inproceedings{chen2025verifying,
  title={Verifying Neural Network Controlled Systems by Combining Taylor Models},
  author={Chen, Liqian and Zhou, Yuan and Wang, Ji},
  booktitle={Engineering of Complex Computer Systems: 29th International Conference, ICECCS 2025, Hangzhou, China, July 2--4, 2025, Proceedings},
  pages={358},
  year={2025},
  organization={Springer Nature}
}

@inproceedings{wang2025verifying,
  title={Verifying Neural Network Controlled Systems by Combining Forward and Backward Reachability Analysis},
  author={Wang, Xinyu and Chen, Liqian and Liu, Zengyu and Li, Minghao and Yin, Banghu},
  booktitle={2025 25th International Conference on Software Quality, Reliability and Security (QRS)},
  pages={315--326},
  year={2025},
  organization={IEEE}
}

@article{hagan2002introduction,
  title={An introduction to the use of neural networks in control systems},
  author={Hagan, Martin T and Demuth, Howard B and Jes{\'u}s, Orlando De},
  journal={International Journal of Robust and Nonlinear Control: IFAC-Affiliated Journal},
  volume={12},
  number={11},
  pages={959--985},
  year={2002},
  publisher={Wiley Online Library}
}

@article{motta2001robot,
  title={Robot calibration using a 3D vision-based measurement system with a single camera},
  author={Motta, Jose Maur{\i}cio ST and De Carvalho, Guilherme C and McMaster, RS},
  journal={Robotics and Computer-Integrated Manufacturing},
  volume={17},
  number={6},
  pages={487--497},
  year={2001},
  publisher={Elsevier}
}

@inproceedings{she2015safety,
  title={Safety verification of hybrid systems using certified multiple Lyapunov-like functions},
  author={She, Zhikun and Song, Dan and Li, Meilun},
  booktitle={International Workshop on Computer Algebra in Scientific Computing},
  pages={440--456},
  year={2015},
  organization={Springer}
}

\end{document}